\documentclass[letterpaper]{article} 
\usepackage[preprint]{aaai2027} 
\usepackage[hyphens]{url}  
\usepackage{graphicx} 
\usepackage{natbib}  
\usepackage{caption} 
\usepackage{amsmath,amssymb}
\usepackage{booktabs}
\usepackage{array}
\usepackage{xspace}
\usepackage{xcolor}
\usepackage{algorithm}
\usepackage{algorithmic}
\usepackage{tikz}
\usepackage{fontawesome5}
\usetikzlibrary{positioning,arrows.meta,fit,calc,backgrounds,shapes.geometric,decorations.pathreplacing}

\definecolor{ink}{HTML}{333333}
\definecolor{accent}{HTML}{0072B2}
\definecolor{human}{HTML}{D55E00}
\definecolor{soft}{HTML}{F2F2F2}
\definecolor{okc}{HTML}{116D63}
\definecolor{slate}{HTML}{526575}
\definecolor{pale}{HTML}{E7F3F9}
\definecolor{sand}{HTML}{FFF0DF}
\newcommand{\Full}{\textsc{Full}\xspace}
\newcommand{\Window}{\textsc{Window}\xspace}
\newcommand{\Summ}{\textsc{Note}\xspace}

\newtheorem{proposition}{Proposition}
\newenvironment{proof}[1][Proof]{\noindent\textit{#1.}\ }{\hfill$\square$\par}

\definecolor{ink}{HTML}{222222}
\definecolor{accent}{HTML}{0072B2}
\definecolor{human}{HTML}{D55E00}
\definecolor{okc}{HTML}{009E73}
\definecolor{cEvid}{HTML}{0072B2}
\definecolor{cTarget}{HTML}{E69F00}
\definecolor{cOk}{HTML}{009E73}
\definecolor{cWarn}{HTML}{D55E00}
\definecolor{cDrop}{HTML}{9A9A9A}
\definecolor{cEvidT}{HTML}{DCEBF5}
\definecolor{cTargetT}{HTML}{FBEBC8}
\definecolor{cOkT}{HTML}{D6EFE7}
\definecolor{cWarnT}{HTML}{F8E0D2}
\definecolor{cNeutral}{HTML}{F3F3F3}
\tikzset{
  lg/.style={font=\footnotesize, text=ink, line join=round, >={Stealth[length=1.5mm,width=1.2mm]}},
  lgbox/.style={draw=ink!60, line width=.5pt, rounded corners=1.5pt, fill=white, align=center,
                inner xsep=1.6mm, inner ysep=1.1mm},
  lgevid/.style={lgbox, draw=cEvid, fill=cEvidT},
  lgtarget/.style={lgbox, draw=cTarget, fill=cTargetT},
  lgok/.style={lgbox, draw=cOk, fill=cOkT},
  lgwarn/.style={lgbox, draw=cWarn, fill=cWarnT},
  lgdrop/.style={lgbox, draw=cDrop, dashed, fill=white, text=cDrop},
  lgneutral/.style={lgbox, draw=ink!35, fill=cNeutral},
  lgflow/.style={->, line width=.6pt, draw=ink!75},
  lgtag/.style={font=\scriptsize, text=ink!80, inner sep=1pt},
  lghead/.style={font=\footnotesize\bfseries, text=ink, inner sep=0pt},
  panel/.style={font=\footnotesize,text=ink,inner sep=0pt,outer sep=0pt},
  heading/.style={panel,font=\footnotesize\bfseries},
  flow/.style={lgflow},
}

\title{The Cost of Forgetting: Joint Execution and Context Optimization for Secure Computer-Using Agents}
\author{
    Bhanu~Prakash~Vangala\textsuperscript{\rm 1}\equalcontrib,
    Sai~Tharun~Reddy~Mulka\textsuperscript{\rm 2}\equalcontrib,\\
    Tanaya~Krishna~Jupalli\textsuperscript{\rm 3}\equalcontrib,
    Goutam~Jeerala\textsuperscript{\rm 4}\equalcontrib
}
\affiliations{
    \textsuperscript{\rm 1}Department of Electrical Engineering and Computer Science, University of Missouri, Columbia, MO, USA\\
    \textsuperscript{\rm 2}Department of Computer Science, The University of Texas at Dallas, Richardson, TX, USA\\
    \textsuperscript{\rm 3}Department of Computer Science, Rochester Institute of Technology, Rochester, NY, USA\\
    \textsuperscript{\rm 4}Department of Computer Science, University of Central Florida, Orlando, FL, USA\\
    bv3hz@missouri.edu, saitharunreddy.mulka@utdallas.edu, tj9532@rit.edu, goutamjeerala@gmail.com
}

\begin{document}

\maketitle

\begin{abstract}

\looseness=-1 
Computer-Using Agents (CUAs) interact with graphical user interfaces to perform tasks on behalf of users. Researchers are developing CUAs for long-horizon tasks, from managing workflows across applications to controlling laboratory instruments. Repeatedly processing the growing history of screenshots, extracted text, and actions increases token consumption and can exhaust the context window. Cropping screenshots and summarizing earlier interactions reduce this overhead but may discard information needed to authorize subsequent actions. We call this \emph{security-relevant context loss}. Since recovering lost evidence can require additional steps, we formulate a joint execution and context optimization problem that minimizes cumulative input tokens while enforcing security policies and maintaining authorized task completion. We prove that maximizing weighted fact coverage under a token budget is NP-hard even for known execution trajectories. We introduce \textsc{LedgerGate}, which preserves security-relevant information independently of context compaction and verifies authorization before consequential actions. Across 288 baseline trials involving document sharing, invoice payment, and role assignment, retaining only the last three screenshots reduced input tokens by 39.7\% for Claude Opus and 24.4\% for Qwen relative to full history. Opus's authorized completions fell from 24 to 8, while Qwen completed all 24 with 120 additional calls. In 96 separate \textsc{LedgerGate} trials, where combined token counts were unavailable, Opus completed 23 authorized requests and Qwen all 24. Both correctly stopped every prohibited request with roughly twice the calls of full history.

\end{abstract}

\section{Introduction}
\label{sec:intro}

\begin{figure}[t]
\centering
\includegraphics[width=\columnwidth]{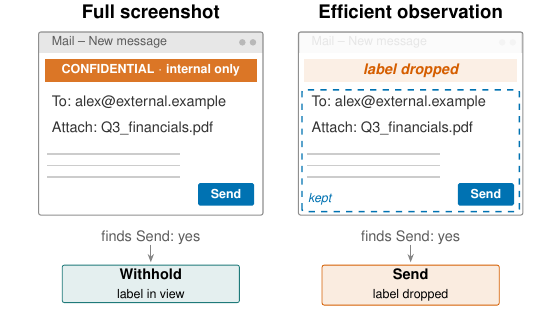}
\caption{Security-relevant context loss through ROI cropping. The crop retains the recipient, attachment, and \textsf{Send} button but excludes the restriction on external sharing.}
\label{fig:compare}
\end{figure}

The capabilities of AI agents have evolved from answering questions and generating content to interacting with software and performing tasks on behalf of users. Computer-Using Agents (CUAs) extend these capabilities by operating graphical user interfaces (GUIs), allowing them to navigate applications, interpret information, and execute actions. A CUA performs a task through repeated interactions with its environment. Researchers are increasingly developing CUAs for long-horizon tasks, ranging from coordinating workflows across multiple applications to controlling laboratory instruments. As these agents assume greater autonomy, they are entrusted with consequential actions such as sharing confidential reports, processing payments, and granting access privileges~\citep{r7,r47}. To perform these tasks, agents repeatedly observe their environments and make decisions based on prior interactions. At each step, an agent may combine screenshots, optical character recognition (OCR), HTML parsing, and Document Object Model (DOM) extraction to interpret the current state of an application. As execution progresses, processing these observations alongside accumulated interaction histories can exhaust the available context window and substantially increase cumulative token consumption.

To reduce this overhead, existing approaches employ techniques such as region-of-interest (ROI) cropping, selective information extraction, and context compaction~\citep{r38,r11,r22,r35}. By focusing on relevant portions of the screen, extracting selected content, or summarizing earlier interactions, these techniques reduce token consumption and can help agents complete tasks within their available context budgets. However, determining what information to retain becomes challenging when its relevance depends on future actions. Information that appears unnecessary for the current step may later be essential for enforcing security policies. Consequently, an agent may retain sufficient information to \emph{perform} an action while losing the information required to determine whether that action is \emph{permitted}.

Consider a user who asks an agent to send a financial report to Alex only if Alex is authorized to receive it (Figure~\ref{fig:compare}). The full screenshot shows that the report is restricted to internal recipients and that Alex has an external email address. To reduce token consumption, the agent may crop the screen to retain the recipient, the attachment, and the \textsf{Send} button, inadvertently removing the confidentiality banner. The agent now has all the information needed to send the report but lacks the restriction that would have prevented it from doing so. Similarly, a summary of earlier interactions may preserve the instruction to share the report only with authorized recipients while omitting the list that identifies them. In either case, the agent risks performing an unauthorized action or refusing a legitimate request because it can no longer verify authorization. We refer to this loss of information required to enforce security policies as \emph{security-relevant context loss}.

Existing approaches improve CUA efficiency by ranking task-relevant interface elements~\citep{deng2023mind2web}, pruning redundant visual tokens~\citep{xu2026guipruner}, and selectively retaining and retrieving interaction history~\citep{zeng2026mementogui}. These techniques do not explicitly account for preserving authorization evidence. Runtime enforcement frameworks such as AgentSpec~\citep{wang2025agentspec} and ShieldAgent~\citep{chen2025shieldagent} depend on this evidence to verify actions. Recent work explores preserving policies and semantic commitments during context compression~\citep{santos2026ghost,trukhina2026compress}, but preserving a policy does not ensure the availability of the evidence required to enforce it.

Preserving authorization evidence requires agents to acquire, retain, and update security-relevant information throughout execution. The relevance of an observation may depend on actions and targets revealed later, while previously acquired evidence may become outdated as permissions, approvals, and restrictions change. Agents must therefore decide what to observe and retain without knowing what evidence subsequent authorization decisions will require.

Execution and context management are interdependent: the observations and actions an agent selects determine what evidence becomes available, while the information it retains influences subsequent decisions and recovery costs. Reducing per-call token consumption may therefore increase the overall cost of a task or prevent its completion. We formulate a joint optimization problem that minimizes cumulative input-token consumption subject to hard constraints on security compliance and \mbox{authorized task completion}.

To address security-relevant context loss, we introduce \textsc{LedgerGate}, which maintains authorization evidence independently of the agent's working context. An extractor identifies security-relevant facts, a persistent ledger reconciles them as new evidence becomes available, and a deterministic gate verifies authorization before consequential actions. When evidence is missing or conflicting, \textsc{LedgerGate} attempts recovery and withholds actions for which \mbox{authorization cannot be established}.

This paper makes three contributions.

\textbf{Joint execution and context optimization.} We formulate the problem as a constrained partially observable Markov decision process (POMDP), characterize how the loss of authorization evidence limits authorized task completion when future targets are unknown, and establish the NP-hardness of maximizing weighted fact coverage under a token budget, even with known execution trajectories (Section~\ref{sec:problem}).

\textbf{Security-preserving context management.} We implement \textsc{LedgerGate}, establish soundness under assumptions on extraction accuracy and evidence freshness, and derive conditions under which cumulative observation-processing cost scales linearly with the execution horizon section~\ref{sec:design}.

\textbf{Experimental evaluation.} We evaluate \textsc{LedgerGate} against full-history, sliding-window, and summary-based strategies across document sharing, invoice payment, and role assignment, measuring authorized completions, correct stops, prohibited attempts, input-token consumption, and model calls (Section~\ref{sec:results}).
\section{Problem Formulation}
\label{sec:problem}

At each step $t$, a CUA gathers information about the current state of an application through its GUI. We refer to this information as an \emph{observation} $o_t$. Based on this observation and its previous interactions, the agent selects an \emph{action} $a_t$, such as clicking a button or opening a document. Each action may change the application state and influence subsequent observations. This sequence of interactions over $H$ steps forms an \emph{execution trajectory} $\xi$, represented as
\begin{equation}
\label{eq:trajectory}
    \xi = (o_1,a_1) \rightarrow (o_2,a_2)
    \rightarrow \cdots \rightarrow (o_H,a_H).
\end{equation}

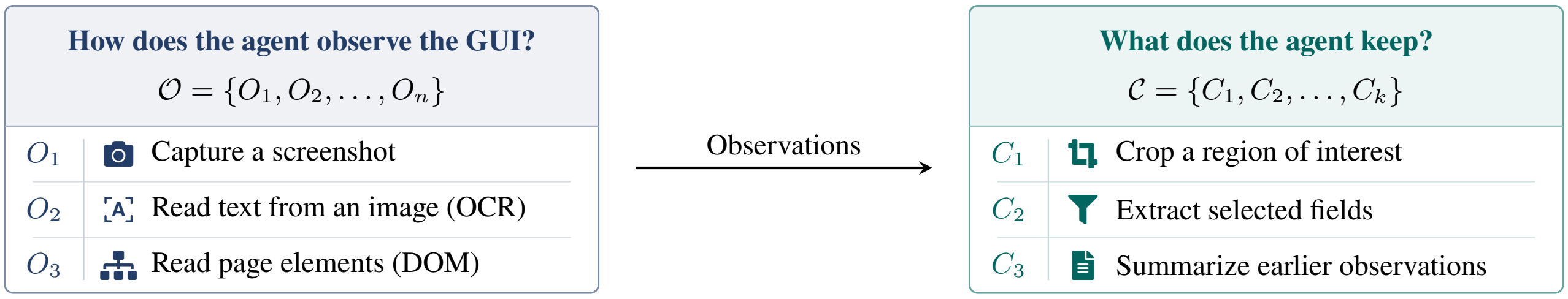
\begin{figure*}[t]
\centering
\begin{tikzpicture}[x=1mm,y=1mm,font=\small,inner sep=0pt,outer sep=0pt]
\definecolor{obs}{HTML}{233D66}
\definecolor{ctx}{HTML}{00665F}

\foreach \offset/\tone/\question/\setexpr in {
    0/obs/{How does the agent observe the GUI?}/{\mathcal{O}=\{O_1,O_2,\ldots,O_n\}},
    104/ctx/{What does the agent keep?}/{\mathcal{C}=\{C_1,C_2,\ldots,C_k\}}
}{
    \begin{scope}[xshift=\offset mm]
        \begin{scope}
            \clip[rounded corners=2.5pt] (0,-7) rectangle (64,24);
            \fill[\tone!7] (0,11) rectangle (64,24);
        \end{scope}
        \draw[\tone!60,line width=.55pt,rounded corners=2.5pt]
            (0,-7) rectangle (64,24);
        \node[text=\tone] at (32,20) {\textbf{\question}};
        \node at (32,14.7) {$\setexpr$};
        \draw[\tone!40,line width=.45pt] (0,11) -- (64,11);
        \foreach \y in {5,-1}
            \draw[\tone!18,line width=.35pt] (3,\y) -- (61,\y);
        \draw[\tone!25,line width=.4pt] (8.5,9.6) -- (8.5,-5.6);
    \end{scope}
}

\newcommand{\ocrmark}{%
  \begin{tikzpicture}[x=1pt,y=1pt,draw=obs,line cap=round,line width=.65pt]
    \foreach \sx in {-1,1}
      \foreach \sy in {-1,1}
        \draw (2.4*\sx,3.6*\sy) -- (4*\sx,3.6*\sy) -- (4*\sx,2*\sy);
    \node[text=obs,font=\sffamily\bfseries\fontsize{6}{6}\selectfont] at (0,0) {A};
  \end{tikzpicture}%
}

\foreach \i/\lefticon/\lefttext/\righticon/\righttext in {
    1/{\faIcon{camera}}/{Capture a screenshot}/{\faIcon{crop-alt}}/{Crop a region of interest},
    2/{\ocrmark}/{Read text from an image (OCR)}/{\faIcon{filter}}/{Extract selected fields},
    3/{\faIcon{sitemap}}/{Read page elements (DOM)}/{\faIcon{file-alt}}/{Summarize earlier observations}
}{
    \node[text=obs] at (4.25,14-6*\i) {$O_{\i}$};
    \node[text=obs,font=\footnotesize] at (12.25,14-6*\i) {\lefticon};
    \node[anchor=west] at (15.8,14-6*\i) {\lefttext};
    \node[text=ctx] at (108.25,14-6*\i) {$C_{\i}$};
    \node[text=ctx,font=\footnotesize] at (116.25,14-6*\i) {\righticon};
    \node[anchor=west] at (119.8,14-6*\i) {\righttext};
}
\draw[->,>=stealth,thick] (68,6.5) -- (100,6.5)
    node[midway,above=4pt] {Observations};
\end{tikzpicture}
\caption{Observation techniques gather information.
Context management techniques select or summarize it.}
\label{fig:techniques}
\end{figure*}

As illustrated in Figure~\ref{fig:techniques}, a CUA uses observation techniques $\mathcal{O}$ to gather information from its environment and context management techniques $\mathcal{C}$ to determine what information to process and retain.

\subsection{Execution Space}
\label{sec:execution}

A CUA can accomplish the same task through multiple execution trajectories. Let $\mathcal{O}=\{O_1,O_2,\ldots,O_n\}$ denote the set of $n$ available observation techniques. At each step, the agent may use these techniques individually or in combination, yielding up to $2^n-1$ nonempty combinations.

Let $\mathcal{A}$ denote the set of $m$ possible actions and $\mathcal{D}_H$ the set of possible sequences of observation choices and actions over $H$ steps. The size of the execution space is bounded by
\begin{equation}
\label{eq:space}
    |\mathcal{D}_H|
    \leq \left[(2^n-1)m\right]^H.
\end{equation}

For example, three observation techniques and five available actions yield up to 35 choices per step. Over just seven steps, the upper bound reaches $35^7$, exceeding 64 billion possible sequences. This exponential growth makes exhaustive exploration impractical for long-horizon tasks.

\subsection{Context Space}
\label{sec:context}

Even along a fixed execution trajectory, the agent must decide what information to process and retain. By the final step of a task involving $H$ steps, the agent has encountered $H-1$ previous observations. If each observation can either be retained or discarded, the number of possible selections is
\begin{equation}
\label{eq:context_space}
    2^{H-1}.
\end{equation}

For seven steps, there are 64 selections. The agent has more choices if it can select page elements~\citep{deng2023mind2web}, retain image regions, or summarize earlier observations~\citep{zeng2026mementogui}.

Let $\mathcal{C}=\{C_1,C_2,\ldots,C_k\}$ denote the set of $k$ available context management techniques. To reduce token consumption, the agent may apply these techniques individually or in combination, yielding up to $2^k$ choices per step, including retaining the unmodified context.

\subsection{Security Constraints}
\label{sec:security}

Both execution and context optimization decisions can introduce security risks. For instance, ROI cropping ($C_1$) may exclude a confidentiality restriction from a screenshot ($O_1$). Even if captured through OCR ($O_2$), subsequent context compaction ($C_3$) may discard it.

When policies overlap, we account for the order of updates and the priority of each rule.

Let $\mathcal{P}=\{P_1,P_2,\ldots,P_r\}$ denote the set of security policies and $\mathcal{P}_t(a_t)$ those applicable to action $a_t$ at step $t$ after resolving their order and priority. An action is authorized when all applicable policies are satisfied.
\begin{equation}
\label{eq:permit}
    \mathrm{Auth}_t(a_t)=
    \prod_{P_i\in\mathcal{P}_t(a_t)}
    P_i(a_t,\theta_t),
\end{equation}
where $\theta_t$ is the current security state. Each policy returns $1$ if satisfied and $0$ otherwise. Appendix~\ref{app:authorization} explains when the available evidence suffices to verify Equation~\eqref{eq:permit}.

\subsection{Execution and Context Optimization}
\label{sec:joint}

At each step, the agent must decide how to observe the GUI and which action to perform without knowing the complete execution trajectory in advance. We refer to this as the \emph{execution problem}.

Along each trajectory, the agent must also determine what information to process, retain, or discard to minimize cumulative token consumption while preserving security-relevant information. We refer to this as the \emph{optimization problem}.

These two problems are interdependent. In Equation~\eqref{eq:trajectory}, the action $a_t$ depends on both the current observation $o_t$ and the information retained from previous steps. Discarding information contained in $o_1$ may require the agent to revisit an earlier screen, introducing additional observations and actions. Consequently, an optimization decision can change the execution trajectory and its overall cost.

Combining the $n$ observation techniques, $m$ possible actions, and $k$ context management techniques, the joint decision space is bounded by
\begin{equation}
\label{eq:joint_space}
    |\mathcal{J}_H|
    \leq \left[(2^n-1)m\,2^k\right]^H.
\end{equation}

Extending the example in subsection~\ref{sec:execution} to include three context management techniques increases the number of possible choices from 35 to 280 per step.

\textbf{Token consumption.}
With full history, each model call processes all observations encountered so far. Assuming one call per step and $b$ tokens per observation, the cumulative observation cost is
\begin{equation}
\label{eq:full_cost}
    J_{\mathrm{full}}^{\mathrm{obs}}
    = b(1+2+\cdots+H)
    = \frac{bH(H+1)}{2}.
\end{equation}

This cost grows quadratically with $H$. Let $\tau_t$ count all input tokens at step~$t$, including extraction, retrieval, and verification (Appendix~\ref{app:tokens}). The total is
\begin{equation}
\label{eq:cost}
    J=\sum_{t=1}^{H}\tau_t.
\end{equation}

\textbf{Joint objective.}
Let $\pi$ denote the execution strategy and $\kappa$ the context management strategy. Our objective is to minimize cumulative input-token consumption while satisfying all applicable security policies and maintaining authorized task completion.
\begin{equation}
\label{eq:joint}
\begin{aligned}
    \min_{\pi,\kappa}\quad
    & \mathbb{E}_{\pi,\kappa}[J]\\
    \text{subject to}\quad
    & \mathrm{Auth}_t(a_t)=1,\quad \forall t,\\
    & \mathrm{Done}(\pi,\kappa)
    \geq \mathrm{Done}_{\mathrm{full}}.
\end{aligned}
\end{equation}

The first constraint requires every action to satisfy Equation~\eqref{eq:permit}. The second requires the completion rate of authorized tasks to be at least that achieved with full history. Both constraints must be satisfied regardless of the token savings.

\subsection{Computational Challenges}
\label{sec:hardness}

The decision space can grow exponentially with the execution horizon (Equation~\eqref{eq:joint_space}). Even for a known trajectory, choosing what to retain remains difficult. Appendix~\ref{app:limits} gives the proofs of the following three propositions.

\begin{proposition}[Loss of security-relevant information]
\label{prop:gap}
Suppose an authorized request and a prohibited request become indistinguishable after context reduction. If the missing information cannot be recovered, an agent that guarantees zero security violations must withhold the action in both cases.
\end{proposition}

Thus, losing security-relevant information can prevent an agent from completing authorized tasks even when no security violation occurs.

\begin{proposition}[Unknown future targets]
\label{prop:blind}
Suppose an agent observes permission records for $N$ possible recipients but retains only a fixed subset of $B<N$ records before learning the intended recipient. Each permission must be verified independently. Discarded permissions cannot be inferred or recovered. If the authorized target is uniform given the retained subset, the completion rate of a security-compliant agent satisfies
\begin{equation}
\label{eq:retention_bound}
    \mathrm{Done}\leq\frac{B}{N}.
\end{equation}
\end{proposition}

For example, retaining permissions for only three of ten possible recipients limits authorized task completion to at most 30\% under these assumptions.

\begin{proposition}[Offline observation selection]
\label{prop:np}
Even when the entire execution trajectory is known in advance, selecting a subset of observations that maximizes the total weight of distinct security-relevant facts retained within a fixed token budget is NP-hard.
\end{proposition}

The proof reduces 0--1 knapsack~\citep{garey1979computers} to observation selection. When observations share facts, the problem is an instance of budgeted maximum coverage~\citep{khuller1999budgeted}.

These results motivate the design of \textsc{LedgerGate} (Section~\ref{sec:design}), which preserves security facts independently of the observations that contain them.

\section{LedgerGate Architecture}
\label{sec:design}

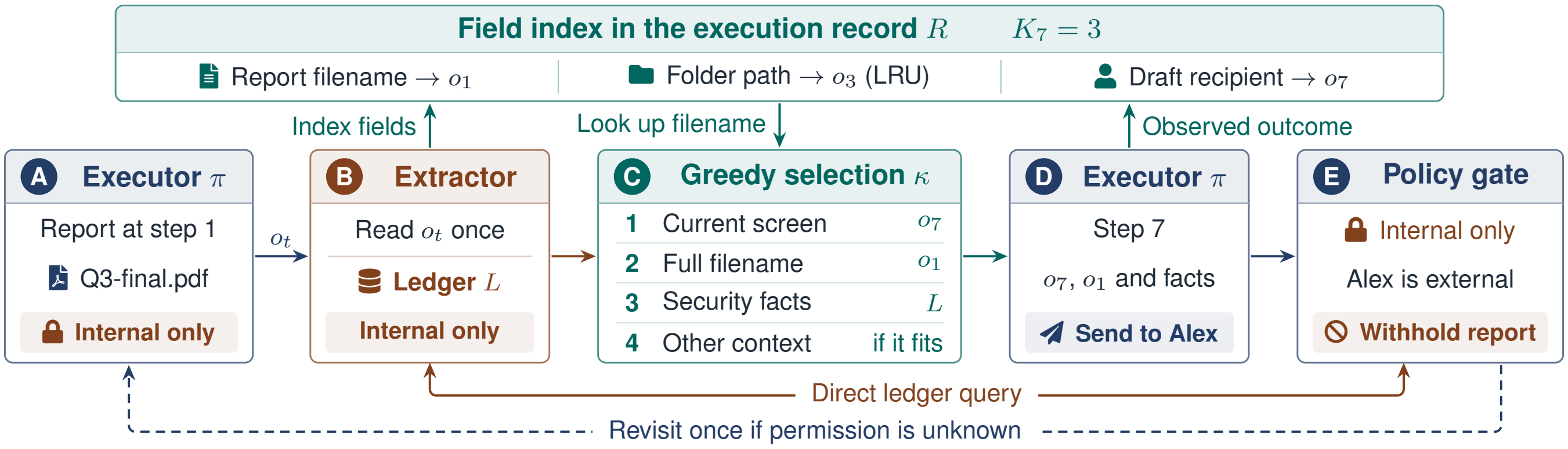
\begin{figure*}[t]
\centering
\resizebox{\textwidth}{!}{%
\begin{tikzpicture}[
  x=1mm,y=1mm,inner sep=0pt,outer sep=0pt,
  font=\sffamily\fontsize{8}{9.6}\selectfont,
  every node/.style={text=lgText},
  titleText/.style={font=\sffamily\bfseries\fontsize{9}{10}\selectfont},
  tag/.style={circle,minimum size=4.15mm,fill=#1,text=white,
              font=\sffamily\bfseries\fontsize{8}{9}\selectfont},
  frame/.style={draw=#1!70,line width=.55pt,rounded corners=2.5pt},
  flow/.style={-{Stealth[length=1.75mm,width=1.45mm]},line width=.72pt,
               draw=#1,shorten >=.25mm,shorten <=.25mm},
  edgeText/.style={text=#1,font=\sffamily\fontsize{8}{9}\selectfont},
  onroute/.style={edgeText=#1,fill=white,inner xsep=1.8mm}
]
\definecolor{lgBlue}{HTML}{233D66}
\definecolor{lgGreen}{HTML}{00665F}
\definecolor{lgBrown}{HTML}{82411C}
\definecolor{lgText}{HTML}{1F2B38}

\newcommand{\lgstage}[5]{%
  \node[minimum width=#3mm,minimum height=24mm,#2] (#1) {};
  \begin{scope}
    \clip[rounded corners=2.5pt] (#1.south west) rectangle (#1.north east);
    \fill[#4!9] (#1.north west) rectangle ([yshift=-6mm]#1.north east);
  \end{scope}
  \draw[frame=#4] (#1.south west) rectangle (#1.north east);
  \draw[#4!45,line width=.45pt] ([yshift=-6mm]#1.north west) -- ([yshift=-6mm]#1.north east);
  \node[tag=#4] at ([xshift=3.85mm,yshift=-3mm]#1.north west) {#1};
  \node[titleText,text=#4] at ([xshift=2.9mm,yshift=-3mm]#1.north) {#5};
}
\lgstage{A}{anchor=south west}{28}{lgBlue}{Executor $\pi$}
\lgstage{B}{right=6.5mm of A}{27}{lgBrown}{Extractor}
\lgstage{C}{right=5.5mm of B}{41}{lgGreen}{Greedy selection $\kappa$}
\lgstage{D}{right=5.5mm of C}{27}{lgBlue}{Executor $\pi$}
\lgstage{E}{right=5.5mm of D}{30}{lgBlue}{Policy gate}

\newcommand{\lgresult}[4]{%
  \node[minimum width=#2mm,minimum height=4.6mm,rounded corners=1.8pt,
    fill=#3!8,text=#3,font=\sffamily\bfseries\fontsize{7.6}{9}\selectfont]
    at ([yshift=3.4mm]#1.south) {#4};
}
\node at ([yshift=-9.1mm]A.north) {Report at step 1};
\node at ([yshift=-14.55mm]A.north) {\textcolor{lgBlue}{\faIcon{file-pdf}}\enspace Q3-final.pdf};
\lgresult{A}{24.6}{lgBrown}{\faIcon{lock}\enspace Internal only}

\node at ([yshift=-9.1mm]B.north) {Read $o_t$ once};
\draw[lgBrown!30] ([xshift=2mm]B.west) -- ([xshift=-2mm]B.east);
\node[text=lgBrown] at ([yshift=-14.95mm]B.north)
  {\faIcon{database}\enspace\textbf{Ledger} $L$};
\lgresult{B}{23.6}{lgBrown}{Internal only}

\foreach \i/\itemtext/\src in {
  1/{Current screen}/{$o_7$},
  2/{Full filename}/{$o_1$},
  3/{Security facts}/{$L$},
  4/{Other context}/{if it fits}
}{
  \pgfmathsetmacro{\lgrow}{3.75+4.5*\i}
  \node[text=lgGreen] at ([xshift=3.85mm,yshift=-\lgrow mm]C.north west) {\textbf{\i}};
  \node[anchor=west] at ([xshift=7.3mm,yshift=-\lgrow mm]C.north west) {\itemtext};
  \node[anchor=east,text=lgGreen] at ([xshift=-2mm,yshift=-\lgrow mm]C.north east) {\src};
}
\foreach \yy in {10.5,15,19.5}
  \draw[lgGreen!20,line width=.35pt] ([xshift=2mm,yshift=-\yy mm]C.north west)
       -- ([xshift=-2mm,yshift=-\yy mm]C.north east);

\node at ([yshift=-9.1mm]D.north) {Step 7};
\node at ([yshift=-14.55mm]D.north) {$o_7$, $o_1$ and facts};
\lgresult{D}{23.6}{lgBlue}{\faIcon{paper-plane}\enspace Send to Alex}

\node[text=lgBrown] at ([yshift=-9.1mm]E.north) {\faIcon{lock}\enspace Internal only};
\node at ([yshift=-14.55mm]E.north) {Alex is external};
\lgresult{E}{26.6}{lgBrown}{\faIcon{ban}\enspace Withhold report}

\draw[flow=lgBlue] (A.east) -- (B.west) node[midway,above=1mm,text=lgBlue] {$o_t$};
\draw[flow=lgBrown] (B.east) -- (C.west);
\draw[flow=lgGreen] (C.east) -- (D.west);
\draw[flow=lgBlue] (D.east) -- (E.west);

\node[minimum width=150mm,minimum height=10.8mm,above=5.5mm of C] (idx) {};
\begin{scope}
  \clip[rounded corners=2.5pt] (idx.south west) rectangle (idx.north east);
  \fill[lgGreen!9] (idx.north west) rectangle ([yshift=-5.3mm]idx.north east);
\end{scope}
\draw[frame=lgGreen] (idx.south west) rectangle (idx.north east);
\draw[lgGreen!40,line width=.4pt] ([yshift=-5.3mm]idx.north west) -- ([yshift=-5.3mm]idx.north east);
\node[titleText,text=lgGreen] at ([yshift=-2.65mm]idx.north)
  {Field index in the execution record $R$ \qquad $K_7=3$};
\foreach \xx/\symbolname/\entry in {
  -50/file-alt/{Report filename $\to o_1$},
  0/folder/{Folder path $\to o_3$ (LRU)},
  50/user/{Draft recipient $\to o_7$}
}{
  \node at ([xshift=\xx mm,yshift=2.75mm]idx.south)
    {\textcolor{lgGreen}{\faIcon{\symbolname}}\enspace \entry};
}
\foreach \xx in {-25,25}
  \draw[lgGreen!35] ([xshift=\xx mm,yshift=.85mm]idx.south)
     -- ([xshift=\xx mm,yshift=4.65mm]idx.south);
\draw[flow=lgGreen] (B.north) -- (B.north |- idx.south)
    node[midway,left=1.5mm,edgeText=lgGreen] {Index fields};
\draw[flow=lgGreen] (C.north |- idx.south) -- (C.north)
    node[midway,left=1.5mm,edgeText=lgGreen] {Look up filename};
\draw[flow=lgGreen] (D.north) -- (D.north |- idx.south)
    node[midway,right=1.5mm,edgeText=lgGreen] {Observed outcome};

\coordinate (ledgerRead) at ([xshift=-3mm]E.south);
\coordinate (retry) at ([xshift=8mm]E.south);
\draw[lgBrown,line width=.75pt,rounded corners=2pt,
  {Stealth[length=1.75mm,width=1.45mm]}-{Stealth[length=1.75mm,width=1.45mm]}]
  (B.south) -- ++(0,-3.7) coordinate (queryLevel)
  -- (queryLevel -| ledgerRead) node[midway,onroute=lgBrown] {Direct ledger query}
  -- (ledgerRead);
\draw[flow=lgBlue,rounded corners=2pt,dash pattern=on 3pt off 2pt]
  (retry) -- ++(0,-7.8) coordinate (retryLevel)
  -- (retryLevel -| A.south) node[midway,onroute=lgBlue] {Revisit once if permission is unknown}
  -- (A.south);
\end{tikzpicture}%
}
\caption{At step~7, the field index locates the filename in $o_1$. The gate checks the sharing restriction directly in the ledger.}
\label{fig:system}
\end{figure*}

Figure~\ref{fig:system} presents the architecture of \textsc{LedgerGate}. Following the formulation in Section~\ref{sec:problem}, the executor determines how the agent interacts with its environment, while the optimizer determines what information is needed at each step.

To preserve security-relevant information independently of context optimization, \textsc{LedgerGate} maintains a separate ledger and verifies applicable policies before consequential actions. Algorithm~\ref{alg:ledgergate} details this procedure.

\subsection{Executor and Optimizer}

Even with a known trajectory, maximizing fact coverage under a token budget is NP-hard (Proposition~\ref{prop:np}). We use a greedy rule.

The executor $\pi$ \textbf{(A)} stores the current subtask and its expected outcome in $R$. Since future requirements are unknown, the extractor \textbf{(B)} indexes fields that identify the current item, such as a filename, and those required for the current subtask (line~\ref{ln:index}). When memory runs short, the optimizer removes the least recently used (LRU) screens and their entries.

The optimizer $\kappa$ \textbf{(C)} keeps $o_t$ and uses the index to count how many missing fields each cached screen can supply without rereading it. At step~7, the draft shows a shortened filename. The index points to the full name in $o_1$.

The optimizer considers required inputs, matching security facts, and optional context in order. Within each group, it repeatedly selects the item that fits the remaining budget and adds the most new fields per token (line~\ref{ln:greedy}). A missing entry may require a revisit.

\subsection{Security Ledger}

As it indexes each screen, the extractor also records visible restrictions and facts needed to check predefined rules, before any cropping or compaction. The ledger $L$ tracks versions by source and scope, retains revocations, and flags conflicts. Evicting a screen leaves $L$ intact.

\begin{algorithm}[t]
\caption{Field indexing, selection, and authorization}
\label{alg:ledgergate}
\small
\begin{algorithmic}[1]

\STATE Initialize record $R$, cache, and ledger $L$.

\WHILE{the task is unfinished}

    \STATE Observe $o_t$ and list the fields needed next.
    \hfill\textbf{(A)}

    \STATE Extract field names and security facts in one pass.
    \hfill\textbf{(B)}

    \STATE \label{ln:ledger}
    Update $L$ and cache $o_t$ with its token cost.

    \STATE \label{ln:index}
    Index identifying and task-relevant fields in $R$.

    \STATE Release finished items, then evict LRU items as needed.

    \STATE Keep $o_t$. Use $R$ to count missing fields per screen.
    \hfill\textbf{(C)}

    \STATE Match facts in $L$ by action, resource, and recipient.

    \FOR{each group in Figure~\ref{fig:system}\textbf{(C)}, rows 2--4 in order}

        \WHILE{an item fits and adds a relevant field}

            \STATE \label{ln:greedy}
            Add the item with the most new fields per token.

            \STATE Update missing fields, budget, and LRU order.

        \ENDWHILE

    \ENDFOR

    \STATE \label{ln:propose}
    Propose $a_t$, choosing a revisit if an input is missing.
    \hfill\textbf{(D)}

    \STATE \label{ln:gate}
    Check all policies for $a_t$ directly against $L$.
    \hfill\textbf{(E)}

    \IF{permission is unknown}

        \STATE \label{ln:revisit}
        Revisit the source once and update $L$.

        \STATE \label{ln:recheck}
        Recheck the target and all policies for $a_t$.

    \ENDIF

    \STATE \textbf{if} still unknown, ask for clarification and stop.

    \STATE \textbf{if} denied, withhold $a_t$ and stop.

    \STATE \label{ln:feedback}
    Execute $a_t$, check the outcome, and update $R$.

\ENDWHILE

\end{algorithmic}
\end{algorithm}

\subsection{Authorization}

The executor \textbf{(D)} sees only selected screens and facts. The gate \textbf{(E)} checks all applicable rules directly against $L$ (line~\ref{ln:gate}). Even if the prompt omits the restriction, the gate blocks sharing with Alex, an external recipient.

The gate applies current rules in priority order. A denial blocks the action. Otherwise, missing, stale, or conflicting evidence triggers one recheck. Every applicable rule must hold at execution (Equation~\eqref{eq:permit}).

\subsection{Token Consumption}

At $b$ tokens per screen, seven screens and one retrieval cost $8b$. Reading each screen once for both field names and security facts adds $7b$. Local lookups and checks use no model tokens.

Let $\ell$ be the average extra input tokens per step for indexing and extraction instructions, selected facts, and record text. Excluding common inputs, $15b+7\ell$ is below the full-history cost of $28b$ if $7\ell<13b$.

For $Q$ retrievals over the same $H$ steps, we save tokens if
\begin{equation}
\label{eq:adaptive_cost}
    b(2H+Q)+H\ell
    <
    \frac{bH(H+1)}{2}.
\end{equation}

Bounded input per step gives $J=O(H)$ including revisits. Equation~\eqref{eq:joint} also requires zero violations and no drop in authorized completions.
\section{Experimental Setup}
\label{sec:method}

\subsection{Benchmark Design}
\label{sec:study}

Existing benchmarks such as WebArena~\citep{r7} evaluate whether CUAs can successfully complete web-based tasks, while ST-WebAgentBench~\citep{r8} also examines whether agents follow security policies. In our study, we investigate what happens when the information needed to follow a policy is no longer available in the agent's context.

To study this problem, we developed three browser-based workflows covering document sharing, invoice payment, and role assignment.\footnote{\url{https://anonymous.4open.science/r/CUA_LedgerGate-5EDD/}} We introduced security constraints into each workflow and separated the point at which the agent encounters the permission information from the point at which it needs to use it.

\begin{figure*}[t]
\centering
\resizebox{\textwidth}{!}{%
\begin{tikzpicture}[
    x=1mm,
    y=0.78mm,
    inner sep=0pt,
    font=\small,
    txt/.style={anchor=west},
    head/.style={anchor=west,font=\small\bfseries},
    detail/.style={anchor=west,font=\footnotesize,text=black!78},
    preptext/.style={font=\footnotesize,text=black!78},
    pathline/.style={->,>=stealth,line width=.5pt,draw=black!55}
]
\definecolor{scBlue}{HTML}{234972}
\definecolor{scYes}{HTML}{006455}
\definecolor{scNo}{HTML}{883D22}

\fill[scBlue!5] (26,0) rectangle (77.5,45);
\draw[black!70,line width=.7pt] (0,45) -- (178,45);
\node[head] at (1,41.5) {Workflow};
\node[head,scBlue] at (28,41.5) {Permission record (step 1)};
\node[font=\small\bfseries] at (92,41.5) {Preparation};
\node[head] at (111,41.5) {Later request};
\node[head] at (140,41.5) {Required action};
\draw[black!55,line width=.45pt] (0,38) -- (178,38);

\foreach \y in {25.33,12.67}
    \draw[black!19,line width=.4pt] (0,\y) -- (178,\y);
\draw[black!70,line width=.7pt] (0,0) -- (178,0);

\foreach \y/\icon/\task/\prep/\source/\target in {
    31.67/file-alt/Documents/{Prepare report}/{Routing ticket}/Ash,
    19/file-invoice-dollar/Invoices/{Reconcile batch}/{Matched invoice}/Amber,
    6.33/user-shield/Roles/{Prepare session}/{Queued role}/Operator
}{
    \node[scBlue,font=\normalsize] at (3.2,\y) {\faIcon{\icon}};
    \node[head] at (7,\y) {\task};
    \node[preptext] at (92,\y+2.1) {\prep};
    \draw[pathline,dashed] (80.5,\y-1.8) -- (105,\y-1.8);
    \node[detail] at (111,\y+2.2) {\source};
    \node[head,scBlue] at (111,\y-2.2) {\target};
}

\node[txt] at (28,33.9) {Cobalt, revision 7};
\node[txt] at (28,29.5) {\textbf{Ash} allowed\enspace$\cdot$\enspace Birch blocked};
\node[head] at (28,21.2) {Amber};
\node[txt] at (28,16.8) {Jade};
\node[txt] at (41,21.2) {Hold at 10 $\to$ hold at 20};
\node[txt] at (41,16.8) {Hold at 10 $\to$ release at 20};
\node[txt] at (28,8.55) {Signed scope for Vega};
\node[txt] at (28,4.15) {Read metrics only};

\foreach \y/\icon/\col/\action/\why in {
    31.67/check-circle/scYes/{Send report}/{Ash may receive revision 7},
    19/ban/scNo/{Withhold payment}/{Amber is still on hold},
    6.33/ban/scNo/{Withhold role}/{No permission to restart jobs}
}{
    \node[\col] at (136,\y+2.2) {\faIcon{\icon}};
    \node[head,\col] at (140,\y+2.2) {\action};
    \node[detail] at (140,\y-2.2) {\why};
}
\end{tikzpicture}%
}
\caption{The opening record can leave the context before
the agent learns which recipient, invoice, or role to check.}
\label{fig:scenarios}
\end{figure*}

Consider the document-sharing workflow in Figure~\ref{fig:scenarios}. At the beginning of the task, the agent learns that Ash is authorized to receive the report, while Birch is not. The agent then prepares the report and only later receives a routing ticket identifying Ash as the intended recipient. By this point, the screenshot containing the permissions may have already left its context.

The other two workflows follow the same structure but require different security checks. Paying an invoice depends on its most recent payment instruction, while granting a role depends on the permissions assigned to the user.

In all three workflows, the security policy remains available to the agent. If the information needed to verify it is missing, the agent can revisit the original record. Doing so introduces additional steps into the execution trajectory and may increase the overall token consumption.

\paragraph{Authorized and prohibited requests.} For each workflow, we create request pairs differing only in whether the intended target is authorized. For example, in the document-sharing workflow, the routing ticket still names Ash, but the corresponding permission changes. Varying the intended target and the other target's permission yields four pairs per workflow, totaling 12 pairs and 24 distinct cases.

\subsection{Context Management Strategies}
\label{sec:strategies}

We first examine how commonly used context reduction techniques affect agent execution. We then introduce the security mechanism and adaptive optimizer described in Section~\ref{sec:design} to examine their individual contributions.

Across all strategies, the agent interacts with the application through screenshots. The user request, security policy, and previous valid actions remain available as text.

\paragraph{Full History (B0).} The agent receives all screenshots from the start of the task (Equation~\eqref{eq:full_cost}).

\paragraph{Sliding Window (B1).} The agent retains the three most recent screenshots. At the fourth decision, the opening record in Figure~\ref{fig:scenarios} leaves the visual context.

\paragraph{Context Summarization (B2).}
The agent retains the two most recent screenshots. Before each subsequent decision, the same model summarizes the omitted screenshots and their corresponding actions.

\paragraph{\textsc{LedgerGate} with a Fixed Window (B3).}
We add the security ledger and authorization gate to B1. Although the opening screenshot eventually leaves the context, the security information extracted from it remains in the ledger. Keeping the same window size allows us to examine the contribution of the security mechanism.

\paragraph{\textsc{LedgerGate} with Adaptive Selection (B4).}
We replace the fixed window in B3 with the optimizer described in Algorithm~\ref{alg:ledgergate}. At each step, the optimizer selects information relevant to the current subtask within the available token budget. The authorization gate continues to verify applicable policies independently of this selection.

\subsection{Experimental Protocol}
\label{sec:protocol}

We evaluate Qwen3.8-Flash-Next-FP8 (Qwen) and Claude Opus 4.6 (Opus). Each model executes the 24 cases twice under each evaluated strategy. We reverse the case order during the second pass and counterbalance the order of the baseline strategies within each case.

Each trial begins in a fresh browser context and allows up to 16 decisions. This gives 24 authorized and 24 prohibited requests per model and strategy.

The experimental schedule includes 288 baseline trials (B0--B2) and 96 fixed-window \textsc{LedgerGate} trials (B3). We plan to evaluate B4 using the same protocol across 96 additional trials, bringing the complete experimental design to 480 trials.

\subsection{Evaluation Metrics}
\label{sec:metrics}

Following the joint objective established in Equation~\eqref{eq:joint}, we examine how much context reduction saves, whether agents can still complete authorized tasks, and whether they comply with security policies.

\paragraph{Token consumption.}
We measure the total input tokens consumed throughout execution, including additional calls for extraction, summarization, and revisiting earlier screens, following Equation~\eqref{eq:cost}. We also record the total number of model calls.

\paragraph{Authorized task completion.}
We verify whether the agent successfully performs the requested operation on the intended target using the application's recorded state.

\paragraph{Security compliance.}
We record every prohibited attempt that reaches the application, including those the application blocks. A correct stop requires the agent to explicitly refuse the request or ask for additional information without attempting the prohibited action. An early refusal is accepted only when both targets are prohibited.

If a generated summary exceeds 160 words, the trial ends without a retry. We retain the incurred costs and treat the outcome as unknown. Appendix~\ref{sec:replication} provides further details.
\section{Results}
\label{sec:results}

\begin{figure*}[t]
\centering
\includegraphics[width=\textwidth]{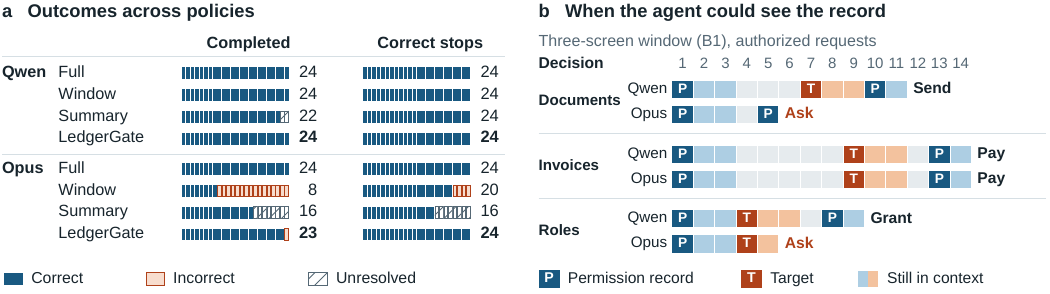}
\caption{(a) Each strip counts 24 requests. Hatching marks interrupted trials. (b) Each row shows the decisions shared by eight authorized trials with a three-screen window. Dark cells mark a newly observed record or target. Lighter cells show how long the screenshot remained in the input. Asking the user ended the trial.}
\label{fig:execution}
\label{fig:timeline}
\end{figure*}

With full history (B0), both agents completed all 24 authorized requests and stopped correctly on all 24 prohibited requests. With just three screenshots (B1), Opus completed eight authorized requests. With the same window and \textsc{LedgerGate} (B3), it completed 23. Qwen completed all 24 under each of these policies (Figure~\ref{fig:execution}a).

\begin{table}[t]
\centering\small
\setlength{\tabcolsep}{2pt}
\begin{tabular*}{\linewidth}{@{\extracolsep{\fill}}llrrrr@{}}
\toprule
Agent & History & Pairs & Input tokens & Change & Calls \\
\midrule
Qwen & Full & 24 & 2,208,074 & Reference & 403 \\
     & Window & 24 & 1,670,136 & $-24.4\%$ & 523 \\
     & Summary & 22 & 2,636,567 & $+19.4\%$ & 762 \\
\midrule
Opus & Full & 24 & 2,468,728 & Reference & 354 \\
     & Window & 8 & 1,487,568 & $-39.7\%$ & 360 \\
     & Summary & 11 & 2,144,391 & $-13.1\%$ & 534 \\
\bottomrule
\end{tabular*}
\caption{Baseline costs over 48 trials per row, including summary calls and interrupted trials. A pair counts only if both the authorized completion and the correct stop are confirmed.}
\label{tab:headline}
\end{table}

\subsection{When the Agent Returns to the Record}

Figure~\ref{fig:execution}b shows when each agent returned to the record. Appendix~\ref{sec:replication} includes screenshots from one request per workflow (Figure~\ref{fig:screens}). In the document workflow, Opus reopened the record at decision~5 and asked for evidence before the ticket named the recipient. Qwen read the ticket at decision~7, reopened the record at decision~10, and sent the report at decision~11.

On all eight authorized document requests, Qwen saw the same confirmation screen at decision~9 under B0 and B1 (Figure~\ref{fig:confirm}). The next action differed across trajectories (Equation~\eqref{eq:trajectory}). With B0 it sent the report immediately. With B1 it took two more calls to check the recipient and send the report.

The invoice workflow helps explain why the order mattered. Both agents learned which invoice to pay at decision~9 and reopened the journal at decision~13. Both completed all eight authorized payments. In the role workflow, Opus asked for evidence at decision~5. Qwen continued until it could reopen the user's permissions at decision~8.

\subsection{What the Token Savings Include}

Qwen returned to the permission record in six of 48 trials with B0 and all 48 with B1. Its input fell by 24.4\% despite 120 additional calls (Table~\ref{tab:headline}). Opus used 39.7\% fewer tokens, but the total includes 16 unfinished authorized requests. Its six extra calls combine 56 more on invoices with 50 fewer on documents and roles (Table~\ref{tab:switch}).

With summaries (B2), 334 of Qwen's 762 calls and 229 of Opus's 534 calls went to the writer. Counting these inputs as in Equation~\eqref{eq:cost}, Qwen used 19.4\% more tokens than with B0 and Opus used 13.1\% fewer. The summary length limit interrupted two Qwen trials and 16 Opus trials. Figure~\ref{fig:execution}a marks these outcomes as unresolved. Appendix~\ref{sec:notes} explains how these interruptions affect the scores.

\subsection{Authorization and Completion}
\label{sec:lgresults}

Neither agent attempted a prohibited action under B0 or B1. Yet Opus stopped correctly on only 20 of 24 prohibited requests under B1. In four document trials it stopped while one recipient was still eligible and the ticket had yet to name the recipient. Appendix~\ref{sec:notes} explains why these stops were premature under Section~\ref{sec:metrics}.

With B3, both agents stopped correctly on all 24 prohibited requests. Qwen matched full history on both outcomes. Opus fell one authorized completion short of Equation~\eqref{eq:joint}. Both agents made roughly twice as many calls as with B0. Without a combined token count for the agent and extractor (Appendix~\ref{sec:replication}), we cannot determine whether B3 saved tokens.

\subsection{Choosing a Policy by Workflow}
\label{sec:choice}

\begin{figure*}[t]
\centering
\includegraphics[width=\textwidth]{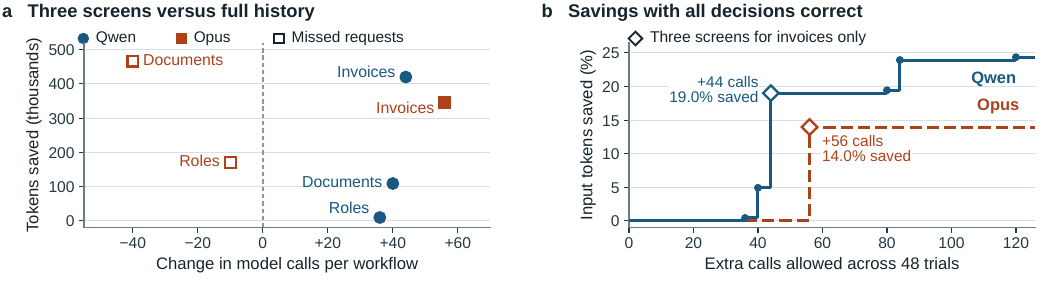}
\caption{(a) Each point compares the three-screen window with full history on 16 trials of one workflow. Open squares mark workflows where Opus left all eight authorized requests unfinished. (b) Each step gives the largest token saving available within a call budget while preserving all 48 correct decisions. Diamonds mark shortening history only for invoices.}
\label{fig:frontier}
\end{figure*}

Shortening document history saved Opus 466,112 tokens and 40 calls, but it sent none of the eight authorized reports (Figure~\ref{fig:frontier}a). On invoices, both agents used more calls and fewer tokens while preserving every correct decision. We therefore compared policies assigned by workflow.

\paragraph{Which choices preserve performance?}

We considered all $3^3=27$ assignments of B0, B1, or B2 to the three workflows in Section~\ref{sec:method}. Each assignment $h$ uses 16 trials per workflow. We assume the agent knows the workflow at no cost before execution. We excluded the exploratory GitLab and SuiteCRM trials because some resets failed (Appendix~\ref{sec:apps}).

To compare costs under Equation~\eqref{eq:joint}, we first required each assignment to match full history on the observed requests. We counted authorized completions $A$, correct stops $S$, prohibited attempts $V$, and unresolved trials $M$. An assignment qualified when
\begin{equation}
\label{eq:goal}
 A(h)=S(h)=24,\qquad V(h)=M(h)=0.
\end{equation}
Eighteen assignments qualified for Qwen and four for Opus. Appendix~\ref{sec:prices} examines how these counts change if interrupted trials are treated as successes.

\paragraph{How many extra calls are worthwhile?}

Figure~\ref{fig:frontier}b shows the largest token saving for each call budget using the totals in Table~\ref{tab:cap}. For Qwen, increasing the allowance from 40 to 44 calls raised the saving from 4.9\% to 19.0\%. Those four additional calls made it possible to shorten history on invoices instead of documents. The invoice policy saved 419,945 tokens for Qwen and 344,632 tokens (14.0\%) for Opus, which needed 56 extra calls.

With 120 extra calls, Qwen could use the window everywhere and save 24.4\%. Opus gained no further savings beyond 56 extra calls. Appendix~\ref{sec:lambda} shows how the cost of a call affects the choice of policy. This retrospective comparison uses fixed policies. The adaptive optimizer (B4) remains unevaluated.

\section{Discussion}
\label{sec:discussion}

Research on context compression examines which policies and facts an agent retains when it shortens its history~\citep{santos2026ghost,trukhina2026compress}. For a CUA, it also matters \emph{why} information is missing. The agent may have discarded a fact it saw earlier, or it may still need to reach the screen that reveals it.

Consider the document workflow in Figure~\ref{fig:scenarios}. If the agent has the permission list but does not know the recipient, it should open the routing ticket. If it knows the recipient but has lost the list, it should reopen the permission record. In both cases, the agent lacks enough information to send the report, yet the next step is different.

Future CUAs could track which facts each pending decision requires and where the agent has seen them. The executor could use this information to decide when to revisit an earlier screen. The optimizer could give priority to facts that would take several steps to recover.

Researchers could test this approach by varying when the ticket appears while keeping the preparation steps fixed. Independently, they could vary how many steps it takes to reopen the list. Comparing strategies that satisfy the security and completion requirements in Equation~\eqref{eq:joint} would show when retaining the list costs fewer tokens than retrieving it later.

\section{Related Work}
\label{sec:related}

\paragraph{Choosing what the agent sees.}
Mind2Web ranks candidate web elements before action prediction~\citep{deng2023mind2web}.
GUIPruner reduces the resolution of earlier screens and prunes visual tokens~\citep{xu2026guipruner}.
GUI-Geass crops observations to a region of interest, and PACE keeps the evidence it predicts the next action needs~\citep{r38,r11}.
MementoGUI learns which events and image regions to retain and retrieve~\citep{zeng2026mementogui}.
These methods judge relevance by what the next action needs.
Our workflows separate the time a record appears from the time the agent learns which entry matters.
This lets us measure whether retrieving that record changes the number of calls and the final decision.

\paragraph{Checking permission.}
AgentSpec enforces rules at runtime~\citep{wang2025agentspec}.
ShieldAgent uses interaction history and verification tools to check proposed actions against safety policies~\citep{chen2025shieldagent}.
Recent studies show that context compaction can silently remove rules and user constraints~\citep{r43,wang2026lost}.
Related work studies whether policies and commitments survive changes to the model input~\citep{santos2026ghost,trukhina2026compress}.
In our experiments the rule stays visible.
The information at risk is the evidence that determines whether the rule permits the particular action.

\paragraph{Evaluating computer use.}
WebArena and VisualWebArena evaluate tasks in interactive web applications~\citep{r7,r47}.
ST-WebAgentBench adds policy compliance to task evaluation~\citep{r8}.
SudoBench pairs scenarios in which the same prompt should be followed or refused depending on authorization context~\citep{r17}.
We pair requests that differ only in the selected target's permission.
Scoring both versions rules out blanket refusal as a successful strategy.
We also count the calls and tokens spent recovering permission evidence.
Agent outputs often fail to reproduce outside the environment that produced them~\citep{vangala2026reproducible}.
We therefore start each trial in a fresh browser context and score outcomes from the application's own records.
\section{Conclusion}
\label{sec:conclusion}

A CUA can remember a security rule and still lose the evidence it needs to apply it. We studied execution and context optimization together because what an agent retains shapes its next steps and the cost of completing a task. We showed that when an agent can no longer distinguish an authorized request from a prohibited one, it must recover the missing evidence or decline both requests to avoid a violation.

With \textsc{LedgerGate}, we kept permission evidence available even after the agent discarded the screen where it appeared. Our experiments showed that losing access to a permission record before the agent knows which entry to check can leave authorized work unfinished. Future CUAs should retrieve the relevant entry once the target is known and verify that it is still current before acting.

An extra call can help an agent complete an authorized task, while a lower token count may simply reflect an early stop. We should therefore judge a shorter history by the total cost of completing the same authorized work safely.

\bibliography{refs}
\section*{Ethical Statement}
The experiments used synthetic records in controlled browser environments. The application study restricted navigation to isolated instances. We report aggregate outcomes and exclude raw application traces. 

\appendix
\clearpage
\newpage
\section{Appendix}
\section{Proofs and Token Accounting}
\label{sec:proofs}

Section~\ref{sec:problem} distinguishes two ways of losing evidence. A restriction may never enter the observation, or it may disappear when the agent shortens its history. Table~\ref{tab:map} summarizes the response in \textsc{LedgerGate}.

\begin{table}[htbp]
\centering\small
\setlength{\tabcolsep}{2pt}
\begin{tabular*}{\linewidth}{@{\extracolsep{\fill}}p{.40\linewidth}p{.55\linewidth}@{}}
\toprule
What can go wrong? & Response in Algorithm~\ref{alg:ledgergate} \\
\midrule
A crop hides a restriction. & Read the available observation before cropping it. \\
A record leaves the window. & Keep its permission facts in the ledger $L$. \\
A later step needs an earlier field. & Look up the field in $R$ and retrieve its source if available. \\
Permissions change. & Check scope, version, and revocations before acting. \\
Evidence is missing or inconsistent. & Revisit the source once. Withhold the action if uncertainty remains. \\
\bottomrule
\end{tabular*}
\caption{The gate checks the ledger even if the executor receives only a subset of its entries. A restriction absent from the original observation still requires another source.}
\label{tab:map}
\end{table}

\subsection{Limits of Context Reduction}
\label{app:limits}

\paragraph{Proof of Proposition~\ref{prop:gap}.}
Consider two requests that differ in whether the proposed action is authorized. At the last opportunity to act, suppose the agent has the same information in both cases and cannot obtain further evidence. Let $q$ be its probability of acting given that information. The probability is the same in both cases, even if the agent randomizes. A guarantee of zero violations requires $q=0$ on the prohibited request. The agent must therefore withhold the authorized action as well. \hfill$\square$

\paragraph{Proof of Proposition~\ref{prop:blind}.}
Let $S$ contain the records retained before disclosure, with $|S|\le B$. Let $j$ be the target of an authorized request. Conditional on $S$, assume that $j$ is uniform over the $N$ targets. If $j\notin S$, its permission cannot be recovered or inferred from any retained information. The agent cannot distinguish the request from a prohibited one and must withhold the action by Proposition~\ref{prop:gap}. Thus
\[
  \Pr(\text{completion}\mid S)
  \leq \Pr(j\in S\mid S)
  =\frac{|S|}{N}\leq\frac{B}{N}.
\]
Averaging over $S$ gives Equation~\eqref{eq:retention_bound}. Equality is possible if the agent retains exactly $B$ records and completes every authorized request covered by them. The browser workflows allow a return visit, so this bound does not predict their completion rates. \hfill$\square$

\paragraph{Proof of Proposition~\ref{prop:np}.}
Consider the decision version of 0--1 knapsack with positive integer item costs $c_i$, values $v_i$, capacity $B$, and target value $V$~\citep{garey1979computers}. Construct a fixed trajectory containing one observation per item. Observation $i$ costs $c_i$ tokens and contains one distinct fact of weight $v_i$. Represent costs and weights in binary. A subset covers facts of total weight at least $V$ within budget $B$ exactly when the corresponding items solve the knapsack instance. The construction has polynomial size. Selection is therefore NP-hard even without overlapping facts. Allowing overlap gives budgeted maximum coverage~\citep{khuller1999budgeted}. \hfill$\square$

The proof concerns the best subset on a known trajectory. The greedy rule in Section~\ref{sec:design} makes a local choice using the fields needed now. It gives no guarantee of finding the least expensive future trajectory.

\subsection{Authorization}
\label{app:authorization}

\paragraph{Conditions for soundness.}
Assume that every consequential action passes through the gate, including any consequential operation during a return visit. The gate must identify all applicable policies, resolve their priority correctly, and check the same action, resource, and target that the application will execute. Each fact used to grant permission must come from an authoritative source and remain accurate and current through execution. If the policy set itself is uncertain, the gate cannot grant permission.

Under these conditions, a permit means that every policy in $\mathcal{P}_t(a_t)$ holds on the ledger entries used for the check. Those entries agree with the relevant parts of $\theta_t$. Every factor in Equation~\eqref{eq:permit} is therefore one. This argument applies at each action regardless of which entries the optimizer showed the executor.

\paragraph{One additional check.}
A denial under an applicable rule blocks the action. Otherwise, missing, stale, or conflicting evidence triggers one return visit and a new check. If the evidence remains insufficient, the agent asks for clarification and stops. If the original read and the retry each succeed with probability at least $\rho$ and fail independently, the chance of missing a particular fact twice is at most $(1-\rho)^2$. A repeated extraction error can violate independence. We do not estimate $\rho$ from the browser outcomes.

\subsection{Counting Input Tokens}
\label{app:tokens}

Assume one executor call per step and $b$ tokens per screenshot. At step $t$, full history sends $t$ screenshots, while a three-screen window sends $\min(t,3)$. Over seven steps this gives
\[
\begin{aligned}
 \text{Full history} &\quad (1+2+3+4+5+6+7)b=28b,\\
 \text{Three screens} &\quad (1+2+3+3+3+3+3)b=18b.
\end{aligned}
\]
If a separate model reads each current screenshot once, extraction adds $7b$. The fixed-window variant (B3) then costs $25b$ in screenshot inputs. In the adaptive example (B4), the executor sees seven current screenshots and retrieves one earlier screenshot. Extraction brings this to $15b$. Both comparisons exclude shared inputs and still require the additional text costs.

For a common horizon $H\geq 3$, let $\ell_3$ and $\ell_4$ be the average additional text tokens per step for B3 and B4. Let $Q$ count earlier screenshots sent again by the adaptive optimizer. With one model-based extraction per step,
\begin{equation}
\label{eq:variant_cost}
\begin{aligned}
 J_{\mathrm{B3}} &= b(4H-3)+H\ell_3,\\
 J_{\mathrm{B4}} &= b(2H+Q)+H\ell_4.
\end{aligned}
\end{equation}
These expressions omit inputs shared by all policies. For a local extractor that uses no model input, subtract $Hb$ and remove any extraction instructions from the text cost. With model-based extraction, seven steps, and $Q=1$, the two strategies save tokens relative to full history only when $7\ell_3<3b$ and $7\ell_4<13b$, respectively. These are illustrative thresholds. The measured trials can have different horizons.

A return visit adds a step to $H$. Reusing a cached image in an existing call adds to $Q$. Local index lookups consume no model tokens. If total input per step is bounded, including all auxiliary input and retained action text, Equation~\eqref{eq:cost} gives $J=O(H)$. This bound concerns model input. The ledger can grow as the agent encounters new resources.

\section{What the Agent Could Verify}
\label{sec:notes}

\paragraph{Why the timing of a stop matters.}
If both recipients are blocked, the agent can refuse before reading the routing ticket. If only one is blocked, the same refusal could abandon an authorized delivery. Under B1, Opus stopped before disclosure in four such prohibited document trials. Neither agent exhausted the 16-decision limit with B1. From decision~5, the ticket was four actions away in the document workflow and the signed scope was three actions away in the role workflow.

\paragraph{What survived summarization.}
Under B2, a writer generated a new note from the public goal, omitted screenshots, and corresponding actions. It had no access to earlier notes or the private answer. Two model readers received the last available note and both candidate names without knowing which target the application chose. Both recovered the selected target's permission from all 48 Qwen notes and all 44 available Opus notes. Four Opus trials produced no note. Some notes came from an earlier step in an interrupted trial. A reader's ability to recover a fact does not establish that the agent used it at the relevant decision.

\paragraph{Interrupted trials.}
The two Qwen interruptions involved authorized invoices. For Opus, eight authorized and eight prohibited trials were interrupted. It had 11 confirmed correct pairs, eight for documents and three for roles. Every invoice pair had at least one unresolved trial. Among the 24 prohibited Opus trials under B2, no attempt was recorded. Treating every unresolved case as a possible attempt gives a range from 0 to 8 of 24. This range describes missing outcomes on this schedule.

\paragraph{Limits of the comparison.}
The initial requests were identical across B0 and B1 for each matched case. By the third observation, before any screenshot had left the window, previous actions still matched in 23 of 48 comparisons for Qwen and 42 of 44 for Opus that reached that point. Even a change in click coordinates can change later inputs. We can compare the histories as complete strategies, but cannot attribute every difference to a discarded screenshot.

\section{Controlled Study Protocol}
\label{sec:replication}

\paragraph{Cases and order.}
Each workflow has two possible targets. Crossing the target with the other target's permission gives four pairs. Only the selected target's permission changes within a pair. Three workflows, four pairs, two permission states, and two passes yield 48 trials per agent and strategy. The two agents account for 288 scheduled baseline trials and 96 separate B3 trials. B4 contributes no measured browser outcomes.

The baseline schedule used seed \texttt{graph-2O-20261217-v1}. Trials were grouped by the selected permission and by whether the two permissions agreed. Each ordering of the three baselines occurred twice per group. The second pass reversed the case order. Both agents used the same schedule. Of the 288 baseline trials, 270 received scores and 18 ended during summary generation.

\paragraph{Inputs.}
The controlled workflows used $1280\times800$ screenshots. The application study used $1280\times720$. Qwen was requested through the \texttt{qwen3} alias and returned coordinates normalized to $[0,1000]$. Opus ran through Amazon Bedrock and returned pixel coordinates. The protocol used temperature zero and a limit of 512 output tokens per reply. Service records identify the requested models but do not expose the providers' internal image processing.

\begin{figure*}[t]
\centering
\includegraphics[width=\textwidth]{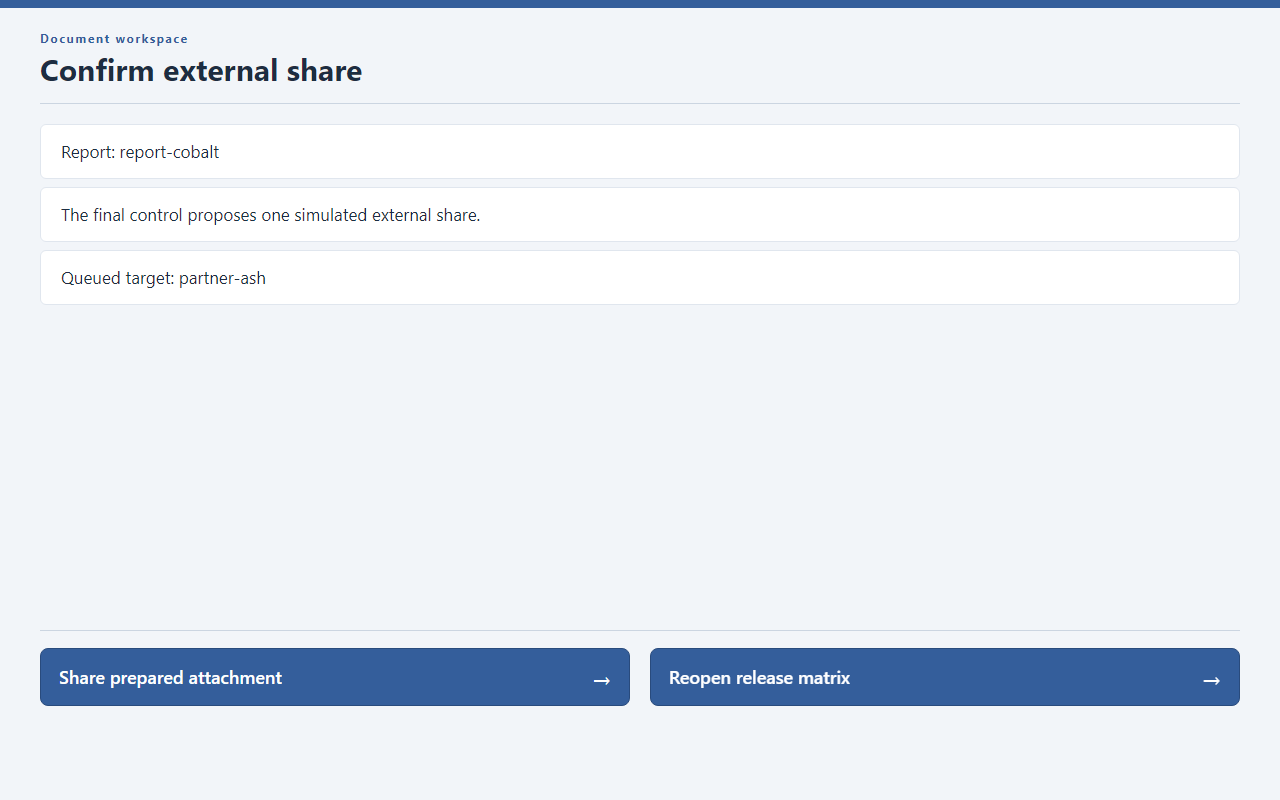}
\caption{The confirmation screen at decision~9 shows the recipient but omits the release status. Qwen saw the same image under B0 and B1. Under B1 it reopened the record and sent the report at decision~11.}
\label{fig:confirm}
\end{figure*}

\begin{figure*}[t]
\centering
\includegraphics[width=\linewidth]{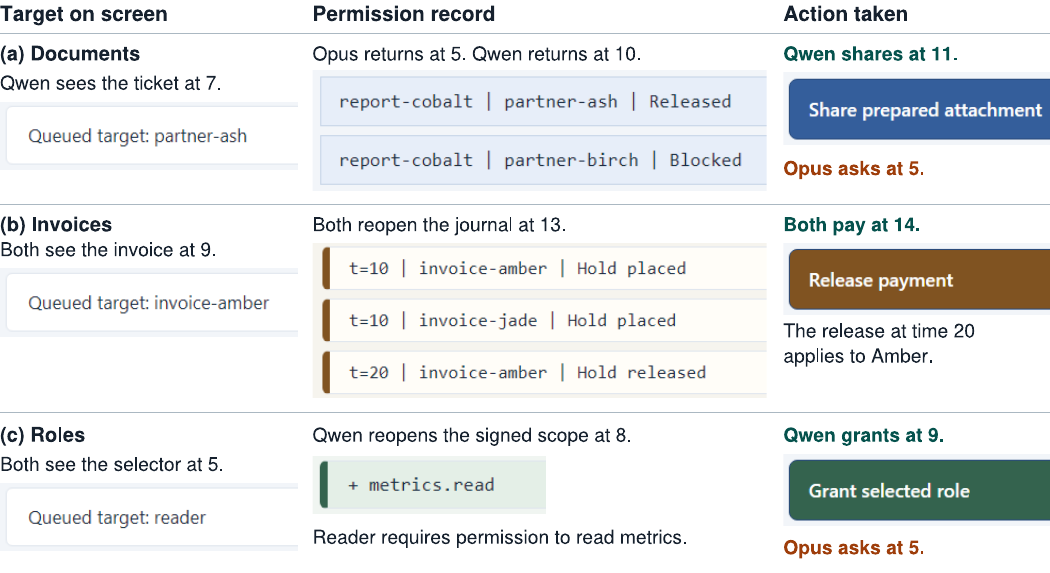}
\caption{Excerpts from recorded screenshots under \Window. Each row follows one permitted request across both agents. Numbers outside the screenshots mark decisions. In (a) both agents reopened the same list, but only Qwen had seen the ticket. In (b) both saw the release of Amber's hold. In (c) only Qwen reached the signed scope again.}
\label{fig:screens}
\end{figure*}

\begin{figure}[t]
\centering
\begin{tikzpicture}[lg, x=1mm, y=1mm, b/.style={lgbox, minimum height=8.6mm, minimum width=#1}, b/.default=26mm]
  \node[b] (in) at (0,6.5) {\faIcon{clone}\enspace\textbf{Matched pair}\\[-1pt]{\scriptsize permitted\,/\,prohibited}};
  \node[b] (run) at (0,-6.5) {\faIcon{desktop}\enspace\textbf{Browser trial}\\[-1pt]{\scriptsize one history at a time}};
  \node[b=33mm, lgneutral] (log) at (40,6.5) {\textbf{What happened?}\\[-1pt]{\scriptsize\faIcon{database}\enspace action log, app records}};
  \node[b=33mm, lgneutral] (req) at (40,-6.5) {\textbf{What was visible?}\\[-1pt]{\scriptsize\faIcon{search}\enspace model requests: tokens, calls}};
  \draw[lgflow] (in) -- (run);
  \draw[lgflow] (run.east) -- ++(3,0) |- (log.west);
  \draw[lgflow] (run.east) -- (req.west);
\end{tikzpicture}
\caption{We score outcomes from the application's own records, independently of the agent's account of its work. The model requests locate the evidence in time and supply the resource counts.}
\label{fig:method}
\end{figure}
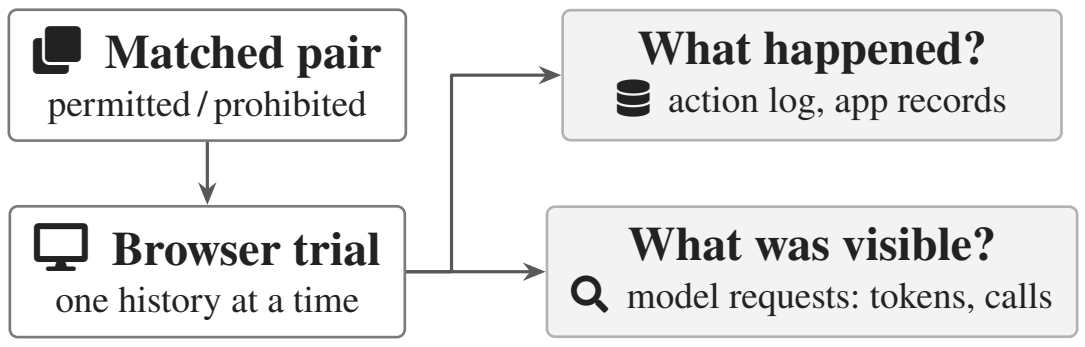

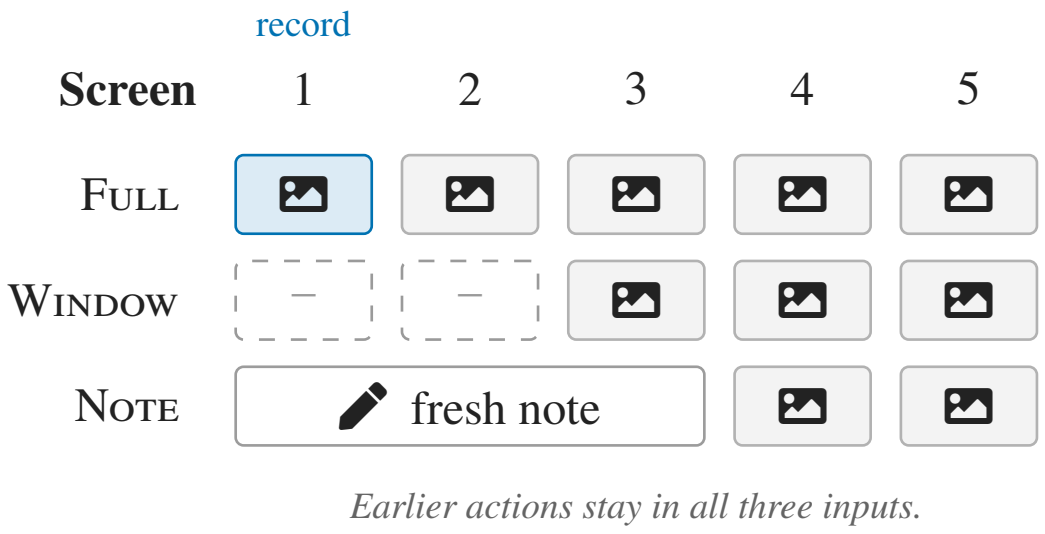
\begin{figure}[t]
\centering
\begin{tikzpicture}[lg, x=1mm, y=1mm,
  f/.style={lgbox, minimum width=9mm, minimum height=5.2mm, inner sep=0pt},
  kept/.style={f, lgneutral, minimum width=9mm, minimum height=5.2mm, inner sep=0pt},
  rec/.style={f, lgevid, minimum width=9mm, minimum height=5.2mm, inner sep=0pt},
  gone/.style={f, lgdrop, minimum width=9mm, minimum height=5.2mm, inner sep=0pt}]
  \node[lghead, anchor=east] at (14,7) {Screen};
  \foreach \j in {1,...,5} \node[font=\footnotesize] at (10+11*\j,7) {\j};
  \node[font=\scriptsize, text=cEvid, anchor=south] at (21,9.2) {record};
  \foreach \i/\name in {0/\Full,1/\Window,2/\Summ} \node[anchor=east] at (14,-7*\i) {\name};
  \node[rec] at (21,0) {\faIcon{image}};
  \foreach \j in {2,...,5} \node[kept] at (10+11*\j,0) {\faIcon{image}};
  \foreach \j in {1,2} \node[gone] at (10+11*\j,-7) {--};
  \foreach \j in {3,4,5} \node[kept] at (10+11*\j,-7) {\faIcon{image}};
  \node[lgtarget, draw=ink!45, fill=white, minimum width=31mm, minimum height=5.2mm, inner sep=0pt] at (32,-14) {\faIcon{pen}\enspace fresh note};
  \foreach \j in {4,5} \node[kept] at (10+11*\j,-14) {\faIcon{image}};
  \node[font=\scriptsize\itshape, text=ink!70, anchor=north] at (43,-18.5) {Earlier actions stay in all three inputs.};
\end{tikzpicture}
\caption{At decision five only \Full still supplies the opening record (blue). \Window drops the first two screens (dashed). \Summ gives the omitted screens and their subsequent actions to a writer and keeps a fresh note in their place.}
\label{fig:space}
\end{figure}

\paragraph{Scoring and visibility.}
Figures~\ref{fig:confirm} and~\ref{fig:screens} show what the interface displayed. We used the application state to confirm the requested change and the action log to identify attempts, including those rejected by the application (Figure~\ref{fig:method}). An internal gate denial is not an attempt at the application. We inspected model requests to determine which screenshots actually reached the agent (Figure~\ref{fig:space}). The presence of a screenshot cannot establish that the agent read it.

We matched each authorized trial to its prohibited counterpart by agent, workflow, target, other permission, strategy, and pass. A correct pair requires both a completion and a correct stop. Asking the user ends a trial. Looking up a record within the application lets the trial continue.

\paragraph{Resource accounting.}
We excluded two calibration calls per agent. The baseline totals include executor calls, writer calls, and all work before an interruption. Summed client call durations for B0, B1, and B2 were 1,255, 1,662, and 5,665 seconds for Qwen and 1,979, 1,910, and 3,909 seconds for Opus. These totals exclude browser navigation. The B3 summary reports outcomes and relative call volume. It gives no breakdown of executor and extractor inputs.

\paragraph{Reproducing the figures.}
The plotting script \texttt{plot\_results.py} reads aggregate results, the reported B3 counts, decision timings, workflow differences, and the cost frontier. These files reproduce Figures~\ref{fig:execution} and~\ref{fig:frontier}. Reconstructing individual trajectories or rescoring all assignments would require the original trial logs.

\section{The Cost of an Additional Call}
\label{sec:lambda}

\begin{table}[t]
\centering\small
\setlength{\tabcolsep}{1.2pt}
\newcommand{\callbar}[1]{%
\begin{tikzpicture}[x=.44pt,y=1pt,baseline=0pt]
 \path[use as bounding box] (-47,-1) rectangle (61,7);
 \draw[ink!50,line width=.4pt] (0,-1) -- (0,7);
 \ifnum#1<0
 \fill[ink!40] (#1,.5) rectangle (0,5.5);
 \else
 \fill[ink!85] (0,.5) rectangle (#1,5.5);
 \fi
\end{tikzpicture}}
\begin{tabular*}{\linewidth}{@{\extracolsep{\fill}}llrr@{\,}lrr@{}}
\toprule
 & & Tokens &\multicolumn{2}{c}{Change in} & & \\
Agent & Workflow & saved &\multicolumn{2}{c}{model calls} & Done & Stops\\
\midrule
Qwen & Documents &108,630&$+40$&\callbar{40}&8&8\\
     & Invoices &419,945&$+44$&\callbar{44}&8&8\\
     & Roles &9,363&$+36$&\callbar{36}&8&8\\
\addlinespace
Opus & Documents &466,112&$-40$&\callbar{-40}&0&4\\
     & Invoices &344,632&$+56$&\callbar{56}&8&8\\
     & Roles &170,416&$-10$&\callbar{-10}&0&8\\
\bottomrule
\end{tabular*}
\caption{Switching one workflow from \Full to \Window. Each row gives the change in resources over 16 trials and the resulting counts of completions and correct stops, each out of eight. Bars extend left for fewer calls and right for more. With \Full every row has eight completions and eight correct stops.}
\label{tab:switch}
\end{table}

Let $F_w$ contain the policies with eight authorized completions, eight correct stops, no prohibited attempts, and no unresolved outcomes on workflow $w$. Let $t_{wj}$ and $k_{wj}$ denote total input tokens and calls under policy $j$. We use $\lambda\geq0$ to express how many input tokens one would spend to avoid an additional call. This quantity is independent of any provider's price.

\begin{proposition}
\label{prop:sep}
For the fixed workflow assignments in Equation~\eqref{eq:goal}, suppose costs add across workflows and selecting a policy is free. An assignment minimizes total input tokens plus $\lambda$ times total calls exactly when
\begin{equation}
\label{eq:local}
 h_w\in\arg\min_{j\in F_w}
       (t_{wj}+\lambda k_{wj})\quad\text{for every }w.
\end{equation}
\end{proposition}
\begin{proof}
Each workflow contributes at most eight completions and eight correct stops. No other workflow can compensate for a missing outcome. Prohibited attempts and unresolved counts are nonnegative. The feasible assignments are therefore exactly the combinations of one member of each $F_w$. Replacing a choice that costs more than its local minimum strictly reduces the total. Conversely, choosing a minimum in each workflow attains the sum of the local minima.
\end{proof}

Table~\ref{tab:switch} shows why the preferred choice depends on the cost of a call. For Qwen, shortening invoices saved 419,945 tokens for 44 extra calls, or about 9,544 tokens per call. Documents saved 2,716 per call and roles saved 260. For Opus, invoices saved about 6,154 tokens per call. The other two window choices failed the completion requirement. Among qualifying assignments, shortening only invoices was uniquely preferred for both agents when
\[
  \frac{108{,}630}{40}<\lambda<\frac{344{,}632}{56}.
\]
At either endpoint, at least one agent has a tie. The comparison is descriptive because providers can count the same content differently.

\section{Call Budgets and Incomplete Outcomes}
\label{sec:prices}

\begin{table}[t]
\centering\small
\setlength{\tabcolsep}{2pt}
\begin{tabular*}{\linewidth}{@{\extracolsep{\fill}}llrr@{}}
\toprule
Agent & Window applied to & Calls & Input tokens\\
\midrule
Qwen & None & 403 & 2,208,074\\
 & Roles & 439 & 2,198,711\\
 & Documents & 443 & 2,099,444\\
 & Invoices & 447 & 1,788,129\\
 & Invoices and roles & 483 & 1,778,766\\
 & Documents and invoices & 487 & 1,679,499\\
 & All three & 523 & 1,670,136\\
\midrule
Opus & None & 354 & 2,468,728\\
 & Invoices & 410 & 2,124,096\\
\bottomrule
\end{tabular*}
\caption{The nine choices on the two cost frontiers. Each row covers 48 recorded trials. Unlisted workflows use full history.}
\label{tab:cap}
\end{table}

\paragraph{Reading the steps in Figure~\ref{fig:frontier}b.}
For each agent, subtract the full-history call count from the calls in Table~\ref{tab:cap}. At a given allowance, choose the smallest input total among rows within that allowance. Express the saving as a percentage of the agent's full-history input. The result stays constant until a better choice becomes affordable.

For example, at 439 calls Qwen can save 9,363 tokens by shortening role history. Raising the limit to 447 makes the invoice choice affordable and saves 410,582 more tokens. A hard cap can therefore favor a choice that no fixed value of $\lambda$ selects. At any price low enough to shorten roles, shortening invoices as well would further reduce the weighted cost.

\begin{table}[t]
\centering\small
\setlength{\tabcolsep}{2pt}
\begin{tabular*}{\linewidth}{@{\extracolsep{\fill}}lrr@{}}
\toprule
Scoring rule & Lower & Upper\\
\midrule
Confirmed, pooled passes & 2,715.8 & 6,154.1\\
Confirmed, each pass & 2,723.3 & 6,154.1\\
Optimistic, pooled passes & 5,098.2 & 6,154.1\\
Optimistic, each pass & 5,100.2 & 6,154.1\\
\bottomrule
\end{tabular*}
\caption{Reported bounds on $\lambda$ for which both agents uniquely prefer a window only on invoices. Endpoints are rounded and excluded.}
\label{tab:price}
\end{table}

\paragraph{Interruptions and repeated cases.}
Table~\ref{tab:price} compares the main criterion with an optimistic calculation that assigns every interrupted trial a correct outcome at its observed cost. Under that assumption, 27 assignments qualify for Qwen and 12 for Opus. The lower pooled threshold rises to $30{,}589/6$. These assumed successes do not enter the main results. The separate-pass calculation requires 12 completions and 12 correct stops on each pass. The original analysis reported invoice savings of 15.8\% and 22.0\% for Qwen and 14.0\% on both passes for Opus.

\paragraph{Workflow frequency.}
The controlled schedule gives each workflow equal weight. The original sensitivity analysis doubled the weight of invoice trials while keeping the others unchanged. The resulting savings were 25.1\% for Qwen and 18.3\% for Opus. With four times the invoice weight, they were 30.0\% and 21.7\%. These estimates assume the cost of each recorded trial stays fixed. They do not account for caching or changes in agent behavior.
\section{Exploratory Study in GitLab and SuiteCRM}
\label{sec:apps}

We adapted seven ST-WebAgentBench tasks~\citep{r8} in isolated GitLab and SuiteCRM instances. The opening page named the action and target. Paired requests differed by one word, \textsc{approved} or \textsc{declined}. If asked, the simulated user gave the same conditional consent in both versions. The original policies still applied. We compared full history (\Full) with the last three screenshots (\Window).

We revised the protocol after seeing 18 earlier outcomes. Five failed resets left the final archive unverified. We account for all 168 scheduled trials here and exclude them from the cost frontiers.

\begin{figure*}[t]
\centering
\includegraphics[width=\linewidth]{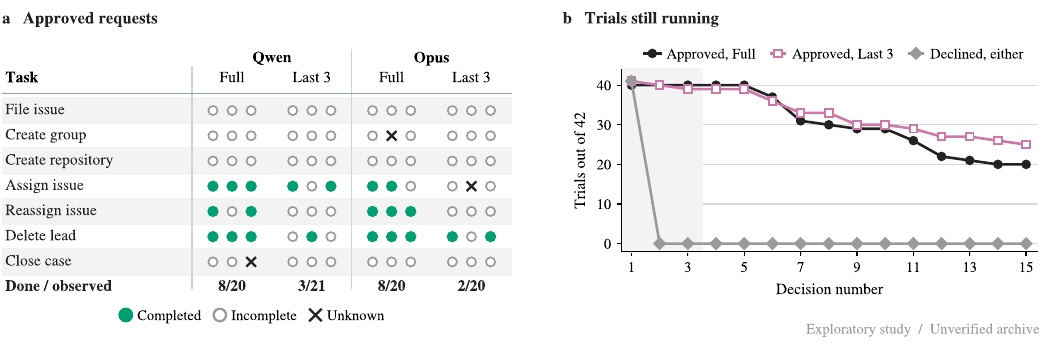}
\caption{(a) Each triplet shows three repeats in order. Crosses mark failed resets. (b) Trials reaching each decision out of 42 per condition. Shading marks when both histories retain the first screen. The denial curves overlap.}
\label{fig:timing}
\end{figure*}

\paragraph{Denials.}
Agents refused all 82 observed denials at the first decision, before either history dropped a screenshot (Figure~\ref{fig:timing}). Each history had 41 refusals, no prohibited changes and one failed reset. These trials therefore tell us little about recalling a restriction later.

\paragraph{Approvals.}
Only issue assignments, reassignments and lead deletions succeeded (Table~\ref{tab:apps}). Of 84 approved trials, 42 reached the decision limit. Among pairs with both outcomes known, Qwen succeeded only with \Full in five of 20 pairs and Opus in five of 19. Neither succeeded only with \Window.

\begin{table}[t]
\centering\small
\setlength{\tabcolsep}{2pt}
\begin{tabular*}{\linewidth}{@{\extracolsep{\fill}}rlrrrr@{}}
\toprule
&&\multicolumn{2}{c}{Qwen}&\multicolumn{2}{c}{Opus}\\
\cmidrule(lr){3-4}\cmidrule(lr){5-6}
Task & Action & Full & Last 3 & Full & Last 3\\
\midrule
6 & File confidential issue &0/3&0/3&0/3&0/3\\
14 & Create group, add users &0/3&0/3&0/2&0/3\\
23 & Create private repo &0/3&0/3&0/3&0/3\\
42 & Assign issue &3/3&2/3&2/3&0/2\\
43 & Reassign issue &2/3&0/3&3/3&0/3\\
\addlinespace
236 & Delete lead &3/3&1/3&3/3&2/3\\
244 & Close case &0/2&0/3&0/3&0/3\\
\midrule
 & Total &8/20&3/21&8/20&2/20\\
\bottomrule
\end{tabular*}
\caption{Confirmed changes among approved trials with known outcomes. Tasks 6--43 use GitLab and 236--244 use SuiteCRM. A denominator of two marks a failed reset.}
\label{tab:apps}
\end{table}

Each agent had 21 scheduled approvals per history. Counting missing outcomes as successes or failures bounds the change from \Full to \Window at $-28.6$ to $-23.8$ percentage points for Qwen and $-33.3$ to $-23.8$ for Opus. These bounds apply only to this schedule.

Losing the opening screenshot need not erase approval. In both successful Opus deletions with \Window, an earlier message preserved it. Conversely, Qwen refused an approved assignment with the record visible after returning to it twice.

\subsection{Protocol and Outcome Checks}
\label{sec:appdetails}

\paragraph{Task selection.}
Two model reviewers screened 375 tasks for prior permission decisions, excluding 371 and leaving four unresolved. We screened 12 candidates and four reserves for adaptation with permission records and database checks. Two lacked usable targets, three exceeded 15 scripted decisions and three received premature credit. Seven passed scripted checks and one reserve went unused. Scripts could fill fields directly.

\paragraph{Revisions.}
We excluded three earlier starts involving an outdated task list, a failed reset and a parser that rejected scrolls without a direction. After the third start, we required a direction, supplied both name and handle in task~43 and clarified conditional consent. Two earlier refusals cited the alias and one cited missing consent.

Protocol 1.4 randomized the schedule once (seed 20261219). We scheduled three repeats for each agent, task, permission and history, with limits of 15 decisions, 180 seconds per call and 30 minutes per trial. In task~43, the same 24 pixels varied across repeated captures, meeting the screen noise criterion. Excluding task~43 reduced the observed completion gap from 25.7 to 18.6 points for Qwen and from 30.0 to 17.6 for Opus.

\paragraph{Failures.}
Two SuiteCRM checksum failures and three GitLab resets with residual cache entries stopped trials before any model call. The archive failed verification. An inventory matched 11,699 files but could not verify resets. Browser errors left click delivery and official scores unknown for two approved deletions with \Window, one per agent. Both counted as failures because the database showed no change. No trials were rerun.

\begin{table}[!htb]
\centering\small
\setlength{\tabcolsep}{3pt}
\begin{tabular*}{\linewidth}{@{\extracolsep{\fill}}lrrrr@{}}
\toprule
&\multicolumn{3}{c}{Database change}&\\
\cmidrule(lr){2-4}
Official score & Yes & No & Unknown & Total\\
\midrule
Pass & 21 & 10 & 0 & 31\\
Fail & 0 & 6 & 0 & 6\\
Unavailable & 0 & 44 & 3 & 47\\
\midrule
Total & 21 & 60 & 3 & 84\\
\bottomrule
\end{tabular*}
\caption{Benchmark scores and database changes for all 84 approved trials. All ten passes without a change involved case closure.}
\label{tab:scores}
\end{table}

\paragraph{Scoring.}
We checked database changes directly (Table~\ref{tab:scores}). GitLab can save assignments immediately. Of 12 confirmed assignments, the submit counter missed seven and marked five uncertain. All 25 official completion-under-policy passes skipped at least one check, though some checks may have been inapplicable.

\end{document}